\IfFileExists{IEEEtran.cls}{\documentclass[10pt,journal,compsoc]{IEEEtran}}{\documentclass[10pt,twocolumn,letterpaper]{article}
\usepackage[top=0.75in,bottom=1in,left=0.625in,right=0.625in,columnsep=0.2in]{geometry}
\usepackage{mathptmx}
\usepackage[compact]{titlesec}
\renewcommand{\thesection}{\arabic{section}}
\renewcommand{\thesubsection}{\thesection.\arabic{subsection}}
\titleformat{\section}{\sffamily\bfseries\normalsize}{\thesection}{0.8em}{\MakeUppercase}
\titleformat{\subsection}{\sffamily\bfseries\normalsize}{\thesubsection}{0.8em}{}
\titlespacing*{\section}{0pt}{1.0ex}{0.6ex}
\titlespacing*{\subsection}{0pt}{0.8ex}{0.4ex}
\newenvironment{IEEEkeywords}{\par\noindent\textit{Index Terms}---}{\par}

\let\origthebibliography\thebibliography
\renewcommand{\thebibliography}[1]{\footnotesize\origthebibliography{#1}\setlength{\itemsep}{0pt}}

\makeatletter\newcommand{\IEEEtitleabstractindextext}[1]{\gdef\@absidx{#1}}\newcommand{\IEEEdisplaynontitleabstractindextext}{\@absidx}\makeatother
}
\usepackage[T1]{fontenc}
\usepackage{amsmath,amssymb}
\usepackage{graphicx}
\usepackage{pdfpages}
\usepackage{booktabs}
\usepackage{tabularx}
\usepackage{xcolor}
\usepackage[hidelinks]{hyperref}
\usepackage{cite}
\graphicspath{{figs/}}

\begin{document}

\title{4D-CTBakeGS: Baking Photorealistic 4D CT\\ into Eulerian Gaussian Splats}

\author{Haruki~Fukuda and Tadashi~Hosoya%
\thanks{H. Fukuda and T. Hosoya are with the Department of Forensic Medicine, Gunma University Graduate School of Medicine, Maebashi, Japan. Corresponding author: haruki1995@gunma-u.ac.jp}}

\markboth{Preprint}{Fukuda and Hosoya: 4D-CTBakeGS}

\IEEEtitleabstractindextext{%
\begin{abstract}
Four-dimensional (4D) computed tomography (CT) records a breathing cycle or heartbeat as a sequence of volumes. Cinematic rendering path-traces every frame on a workstation, so only images or videos with a fixed viewpoint, cut plane, and time point can be exported. Gaussian splats bring such renderings of static CT to web browsers, but no method converts 4D CT without training or registration. We present 4D-CTBakeGS, which converts 4D CT into one set of splats with fixed positions shared by all phases; only their attributes are re-baked per phase, and intermediate times are interpolated. Two additions keep the fixed splats accurate: each splat takes its center and shape from the moments of its cell's content to follow sub-cell motion, and a color baked without shadows corrects surfaces exposed by cutting. On eight data sets and four transfer functions, sharing the splats cost at most 0.14 dB in foreground PSNR against per-phase conversion (1.0 dB for bone) and made playback continuous. The two additions, which per-phase conversion could also adopt, raised the shared set up to 1.7 dB above it in wide views and 7.3 dB in cut views. Ten phases were converted in 3--4 min and played at 53--215 fps.
\end{abstract}

\begin{IEEEkeywords}
Gaussian splatting, 4D CT, cinematic rendering, time-varying volume visualization, web-based visualization.
\end{IEEEkeywords}}

\maketitle
\IEEEdisplaynontitleabstractindextext

\begin{figure*}[t]
\centering
\includegraphics[width=\textwidth]{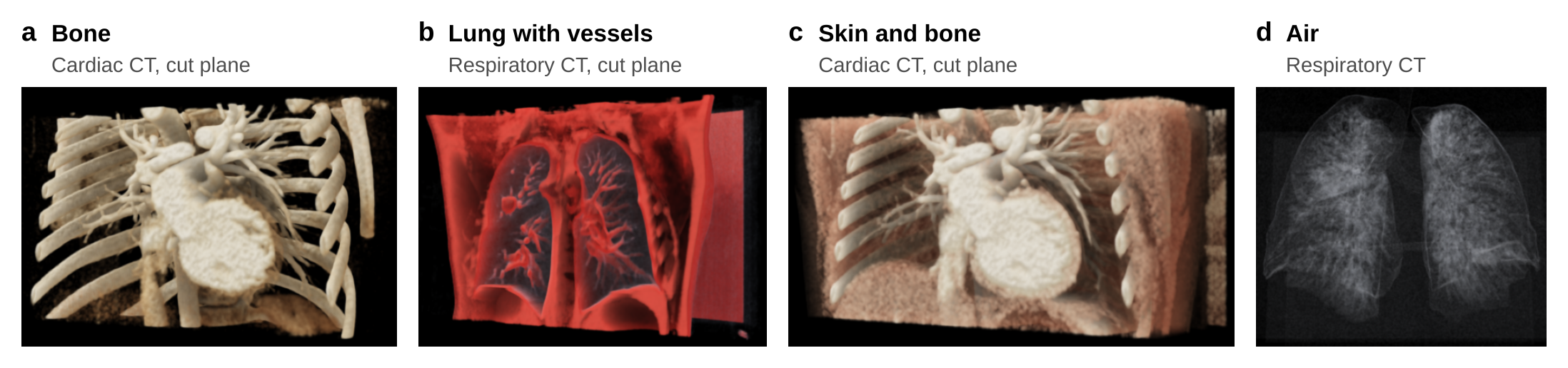}
\caption{4D CT converted, without training, into one set of Gaussian splats per data set and transfer function, and rendered in a web browser; one panel for each transfer function evaluated in this paper, at phase 0. Each set represents all ten phases with splats fixed in place, and the times between phases are interpolated. (a) Bone and (c) skin and bone: cardiac CT \cite{Lasso2022}; (b) lung with vessels and (d) air: respiratory CT, DIR-Validation case 1 \cite{Vandemeulebroucke2011}. (a--c) Cut plane through the center of the volume, seen from 35$^\circ$; (d) front view without a cut.}\label{fig:teaser}
\end{figure*}

\section{Introduction}
A four-dimensional (4D) CT records a breathing cycle or heartbeat as a sequence of volumes representing discrete phases of the cycle \cite{Ford2003,Keall2004}. Whether the aim is to account for lung tumor motion during radiotherapy \cite{Keall2006} or to measure the aortic root before valve implantation \cite{Blanke2019}, understanding anatomical changes across phases is critical. Cinematic rendering processes each phase using simulated light transport, revealing anatomical features through shadows and depth that conventional volume rendering lacks \cite{Kroes2012,Eid2017}. By rotating, sectioning, and pausing a beating heart at any time point, a viewer can readily appreciate anatomical structures and their spatial relationships that are less apparent in a stack of 2D slices. However, because every frame is path-traced directly from the volume, interactive visualization remains limited to the workstation. Only images or videos with fixed viewpoints, cut planes, and time points can be exported.

3D Gaussian splatting \cite{Kerbl2023} represents a scene using millions of anisotropic Gaussians and enables real-time image rendering in web browsers. For static CT, Gaussians trained on path-traced images can reproduce cinematic renderings \cite{Niedermayr2024,Kleinbeck2025}, and cut planes have been added by learning \cite{Li2025} and in closed form \cite{Gao2026}. However, these methods require scene-specific training, which takes minutes to hours. In our earlier study, we introduced CTBakeGS \cite{Fukuda2026}, which eliminates the need for training. Given a known volume, transfer function, and lighting configuration, CTBakeGS computes the color and opacity of one Gaussian (splat) per cell directly from the volume, with the illumination precomputed and stored in the color (baked). The conversion takes approximately one minute in a web browser, but the method is limited to single-volume data.

For 4D CT, however, no such conversion method exists, and straightforward extensions of existing methods have important limitations. Dynamic Gaussian representations optimize trajectories or deformation fields using images from every time step \cite{Luiten2024,Wu2024,Yang2024}. For 4D CT, where the volumetric data are already available at every phase, reproducing path-traced views through these approaches requires training for every data set. Alternatively, independently converting each phase with CTBakeGS yields $K$ unrelated sets because the spatial partitioning, and thus the position of each splat, is derived independently from each volume. Playback is therefore limited to switching between these sets. Deforming a shared set of Gaussians could preserve correspondence across phases, but this approach requires deformable image registration, whose errors would propagate into the rendered image. Keeping Gaussian positions fixed while varying only their visual attributes could avoid both problems. However, fixed-position Gaussians have so far only been used to represent static geometries, such as vessels containing flowing contrast agents \cite{Zhang2024,Liu2025}. Whether this representation can accurately capture anatomical motion, and how its rendering quality compares with independent per-phase conversion and registration-based deformation, both at the original phases and at intermediate time points, remain open questions.

Our approach follows the CT acquisition process, in which every phase is sampled on the same spatial grid, with only the voxel values changing over time. We give the splats the same property and call them Eulerian splats. A single set of splats is established using a spatial partition that covers all phases, and only their visual attributes are recomputed (re-baked) for each phase. Intermediate time points are obtained through linear interpolation (Fig. 1). To capture sub-cell motion, the center and shape of each splat are determined from the first and second moments of the contents of its corresponding cell. The opacity is also corrected to account for changes in projected area. However, illumination baked into the splat color can produce inaccurate shading on surfaces exposed by cutting. To address this problem, we also store a color baked without shadows and blend toward this color near the cut plane, where the splats are truncated exactly \cite{Gao2026}.

We evaluated the conversion of eight 4D CT data sets across four transfer functions against path-traced references with diffuse illumination. Sharing the splats cost at most 0.14 dB at the phases against separate conversion of each phase (1.0 dB for bone). However, it enables continuous playback, with the change spread evenly over each phase interval instead of occurring as a single switch. The gains in fidelity are due to the sub-cell moments and the cut color, both of which can also be applied to separate conversion. With these enhancements, the shared set exceeded separate conversion by up to 1.7 dB in wide views and 7.3 dB in cut views while matching the quality of splats deformed by a registration field at each phase. Between the phases, moving the splats remained superior for translucent material (Section 5). A ten-phase conversion took 3--4 min with the converter and viewer running in a web browser. The contributions of this study are as follows:

\begin{itemize}
\item Eulerian splats: one fixed set shared by all phases, built from the envelope of the sequence, with per-phase attributes and linear interpolation over time (Sections 3.2, 3.5).
\item Sub-cell moments with an area-preserving opacity, which allow fixed splats to track sub-cell motion (Section 3.3).
\item A cut color that corrects baked illumination on surfaces exposed by a cut plane, combined with exact truncation (Section 3.6).
\end{itemize}
\section{Related Work}
\subsection{Rendering CT Volumes that Change over Time}
Direct volume rendering integrates emission and absorption along viewing rays \cite{Levoy1988,Max1995}. Cinematic rendering replaces local shading with Monte Carlo path tracing at the cost of many samples per pixel \cite{Kroes2012,Eid2017}. For time-varying volumes, earlier work reused the partial images of sub-volumes that changed minimally between time steps \cite{Shen1999} or compressed the sequence for decoding during playback \cite{Lum2001,Guthe2001}. These methods render from the volume; hence, the viewing device must store and sample it at every frame. Conversely, we convert the sequence once into primitives drawn by a rasterizer, with the illumination computed in the conversion.

\subsection{Gaussian Splats for Volume Visualization}
Splatting began as a volume-rendering technique \cite{Westover1990} and gained an alias-free footprint from elliptical weighted average filtering \cite{Zwicker2001}. 3D Gaussian splatting made the primitives anisotropic, optimizable, and fast to rasterize \cite{Kerbl2023,Yu2024}. For volume data, most methods train the Gaussians on rendered images to display path-traced views on mobile devices \cite{Niedermayr2024} and on headsets with separable anatomical layers \cite{Kleinbeck2025}, or to keep the transfer function and lighting \cite{Tang2025a,Dyken2025} or the style \cite{Tang2025b} editable. Others shorten or replace the training. VBM maps the wavelet coefficients of the volume to Gaussians in closed form before fine-tuning them \cite{Li2026}, and VVGT predicts the Gaussians with a feed-forward network \cite{Wang2026}. CTBakeGS \cite{Fukuda2026} needs neither: it places one Gaussian per cell and bakes the illumination computed from the volume into its color. All these methods represent a single volume. We extend the construction of CTBakeGS to a sequence.

A splat straddling the cut plane can only be retained or dropped entirely. ClipGS learns the truncation of each Gaussian \cite{Li2025}, RaRa Clipper ray-traces the straddling Gaussians \cite{Li2025b}, and XClipGS derives the truncated footprint in closed form \cite{Gao2026}, which we adopt. XClipGS takes the color of the newly exposed surface from reference views rendered with cut planes, whereas we bake it (Section 3.6).

\subsection{Dynamic Gaussian Representations}
We group the methods for dynamic scenes based on what they keep fixed. Dynamic 3D Gaussians optimize the position and rotation per time step and retain the other attributes \cite{Luiten2024}. Other methods deform a canonical set with a learned field \cite{Wu2024,Yang2024}, or define primitives in space and time \cite{Yang2024b,Li2024}. SplitGaussian separates a static part, whose appearance may vary with time, from a deformed part \cite{Cheng2025}. All these approaches are optimized against many images at each time step. Conversely, our splats keep every position fixed; only their attributes vary. This resembles the static part of \cite{Cheng2025}, but it applies to the whole scene, with attributes computed from the data. The Lagrangian variant (Section 3.8) corresponds to a deformation field obtained from registration instead of being learned.

\subsection{Gaussians for Dynamic Medical and Scientific Volumes}
Gaussians with learned deformation also reconstruct a time-resolved attenuation volume from projections \cite{Yu2025,Huang2025}; their output, 4D CT, is our input. In digital subtraction angiography, in which the vessels are static and the contrast agent moves, Gaussians with a fixed geometry carry learned time-dependent opacity or attenuation \cite{Zhang2024,Liu2025}. They keep positions fixed and vary attributes, as our splats do. However, they assume that the geometry does not move; our splats represent tissue that moves through the cells, with attributes computed from the volumes. VolSegGS represents time-varying simulation volumes with learned deformable Gaussians for segmentation and tracking \cite{Yao2025}.

\section{Method}
Let $V_0$, \ldots{}, $V_{K-1}$ : $\Omega $ $\to$ $\mathbb{R}$ be $K$ CT volumes of a single subject, sampled on a common voxel grid over $\Omega $ $\subset $ $\mathbb{R}^{3}$ and ordered along one physiological cycle. A transfer function $T$ maps a CT value to an emission color and an extinction coefficient, and $L$ is an illumination comprising a key light and a sky dome. We seek $m$ anisotropic Gaussians with attributes that depend on a continuous time $t\in$ $[0,K)$, such that splatting approximates the direct volume rendering under ($T$, $L$) for every viewpoint, every $t$ and any cut plane, without optimization against rendered views and without a motion model of the anatomy.

Our method computes one set of anisotropic 3D Gaussians whose positions are fixed in space and whose other attributes are stored per phase (Fig. 2). It comprises a partition shared by all phases (Section 3.2), per-phase attributes that follow motion inside a cell (Section 3.3), a shading rule that holds for every viewer (Section 3.4), and operators at rendering time for intermediate times, cut planes, and translucent material (Sections 3.5--3.7). Positions are in millimeters in the patient frame. The notation is listed in Table S1 of the supplementary material.

\begin{figure*}[!tbp]
\centering
\includegraphics[width=0.8\textwidth]{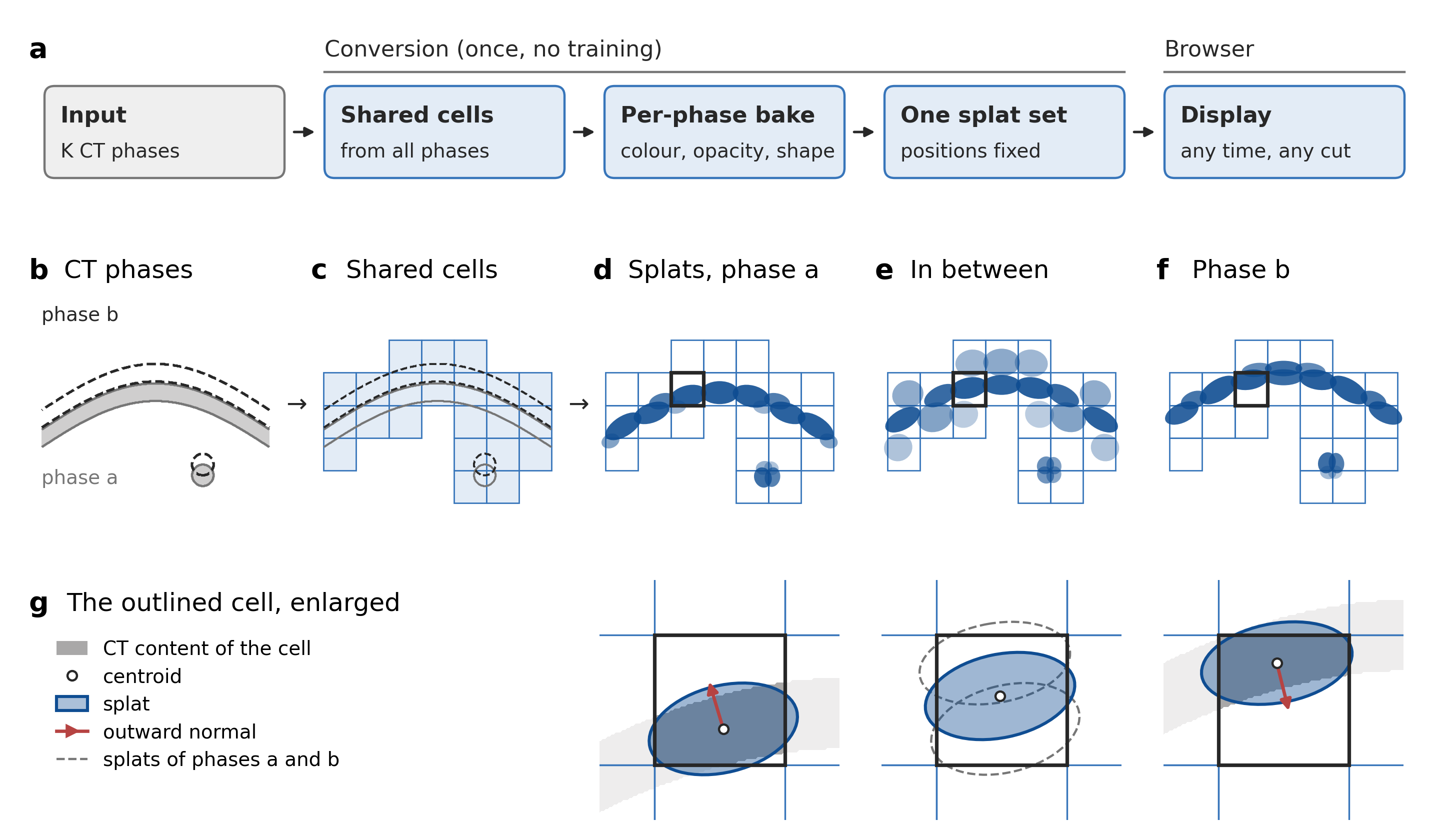}
\caption{Overview of the method. (a) Conversion, done once and without training: one partition is built from all phases, the attributes of every splat are baked per phase, and one splat set is stored; the browser interpolates the attributes between phases. (b--f) The steps on a two-dimensional example. (g) One cell at phase a, halfway and at phase b: its content, the centroid and covariance ellipse of the splat (Section 3.3) and the outward normal used for shading (Section 3.4).}
\label{fig:overview}
\end{figure*}

\subsection{Preliminaries}
\textbf{Gaussian splatting.} A scene is a set of Gaussians with mean $\mu _i$, covariance $\Sigma _i$, color $c_i$ and opacity $\alpha _i$. 3D Gaussian splatting projects each covariance with the local affine approximation of the camera \cite{Zwicker2001} and composites the depth-ordered splats front to back \cite{Kerbl2023},

\begin{equation}
\begin{gathered}
I(p) = \sum_{i} c_i\, w_i(p) \prod_{j<i} \bigl(1 - w_j(p)\bigr) \\ w_i(p) = \alpha_i \exp\!\Bigl(-\tfrac{1}{2}\,(p-\hat\mu_i)^{\top} A_i^{-1} (p-\hat\mu_i)\Bigr)
\end{gathered}\tag{1}
\end{equation}

\noindent where $\hat{\mu}_i$ and $A_i$ are the projected mean and the 2$\times$2 projected covariance.

\textbf{CTBakeGS.} CTBakeGS \cite{Fukuda2026} partitions the volume into cubic cells without optimization. Cell i yields one isotropic Gaussian with mean $x_i$ and standard deviation $\sigma _i$ = $\kappa $ $h_i$, whose color and opacity are baked through a GPU pass from 27 stratified samples of the classified and illuminated volume:

\begin{equation}
(c_i,\ \alpha_i) = \mathcal{B}\bigl(V,\, T,\, \Lambda_{V,L};\; x_i,\, h_i\bigr) \tag{2}
\end{equation}

\noindent where $\Lambda _{V,L}$ is a light volume, shared with the reference renderer, that stores the visibility of the sky dome and the transmittance toward the key light. Samples are shaded with the normalized gradient of V. With $\tau _cell$ the optical depth of the cell along one edge, the splat receives $\tau _i$ = $\tau _cell$ $h_i^{2}$/(2$\pi \sigma _i^{2}$), so that its optical depth integrated over the footprint equals that of the cell over its face. A cell with $\tau _i$ below $\tau _{0}$ = $-$ln(1 $-$ $\alpha _{0}$) is kept with probability $\tau _i$/$\tau _{0}$ at opacity $\alpha _{0}$, which preserves the expected optical depth of translucent regions and yields a set close to a target size $M$.

Three properties of (2) matter in what follows. The operator is deterministic for a given cell. Therefore, the same cell can be evaluated against a different volume. Illumination is baked into $c_i$, so a cut plane exposes splats colored in the shadow of material removed by the cut. The baked color is view-independent, whereas the reference shading depends on the viewing direction. The released CTBakeGS evaluates it for one fixed direction and loses specular highlights \cite{Fukuda2026}.

\subsection{An Eulerian Splat Set with Per-Phase Attributes}
We fix the splats in space, as the voxel grid of the CT is fixed, and let only their attributes change with the phase.

\textbf{Shared support.} Let {($x_i$, $h_i$)}, i = 1, \ldots{}, n, be the cells in a single partition. For every phase $k$, we recompute the light volume and evaluate the baking operator for the same cells.

\begin{equation}
(c_{i,k},\ \alpha_{i,k}) = \mathcal{B}\bigl(V_k,\, T,\, \Lambda_{V_k,L};\; x_i,\, h_i\bigr), \qquad k = 0,\dots,K-1 \tag{3}
\end{equation}

Stochastic retention is evaluated per phase, and a splat is kept if it is retained in at least one phase,

\begin{equation}
\begin{gathered}
\mathcal{S} = \bigl\{\, i \;:\; \exists\, k \ \text{such that cell } i \text{ is retained in phase } k \,\bigr\} \\ m = |\mathcal{S}|
\end{gathered}\tag{4}
\end{equation}

\noindent such that a cell that is empty in one phase and occupied in another exists throughout the cycle and only varies in opacity. Each splat $i$ $\in $ $S$ thus carries a time-independent support ($x_i$, $h_i$) and one attribute tuple per phase,

\begin{equation}
\theta_{i,k} = \bigl(c_{i,k},\ \alpha_{i,k},\ c^{\circ}_{i,k},\ \mu_{i,k},\ \Sigma_{i,k}\bigr) \tag{5}
\end{equation}

\noindent whose remaining components are defined in Sections 3.3 and 3.6. The shared support gives every splat the same identity in all phases. Therefore, the attributes can be interpolated in time without establishing correspondences.

\textbf{Partition from all phases.} CTBakeGS creates a cell when $T$ assigns a visible opacity to some value in the range of CT values around it, and splits it into eight when this range crosses a flank of $T$, down to the smallest cell size chosen to meet the target $M$. Applied to one reference phase, these tests leave no cell where the content is transparent in that phase and visible in another, as for lung parenchyma under a narrow window during respiration. Therefore, we apply both tests to the range over the entire cycle, obtained from the voxel-wise envelope

\begin{equation}
\underline{V}(x) = \min_{k} V_k(x), \qquad \overline{V}(x) = \max_{k} V_k(x) \tag{6}
\end{equation}

\noindent such that a cell exists wherever the content is visible in at least one phase, independently of a reference phase.

\subsection{Sub-Cell Moments and Opacity}
A fixed isotropic Gaussian at the cell center has two shortcomings in the Eulerian setting. It blurs an interface that crosses the cell and cannot represent a sub-cell displacement of that interface, which would quantize motion to the cell size. Therefore, for each cell and phase, we estimate the first two moments of the visible material inside the cell. With $\xi $ the cell-local coordinate and $\tau _k$ the extinction,

\begin{equation}
m_{i,k} = \frac{\int \tau_k\, \xi \,\mathrm{d}\xi}{\int \tau_k \,\mathrm{d}\xi}, \qquad
C_{i,k} = \frac{\int \tau_k\, \xi \xi^{\top} \mathrm{d}\xi}{\int \tau_k \,\mathrm{d}\xi} - m_{i,k}\, m_{i,k}^{\top} \tag{7}
\end{equation}

\noindent where the integrals extend over the cell and are evaluated using three additional bake passes with $q^3$ samples per cell. The centroid indicates where the visible material concentrates in the cell, whereas the second moment captures its spread. A uniformly occupied cell has $m=0$ and $C=I/12$. Normalizing by this reference, the mean and covariance of splat $i$ in phase $k$ are

\begin{equation}
\begin{gathered}
\mu_{i,k} = x_i + h_i\, R\, m_{i,k} \\ \Sigma_{i,k} = \sigma_i^{2}\; R\, N_{i,k}\, R^{\top} \\ N_{i,k} = 12\,\bigl(C_{i,k} + \varepsilon I\bigr)
\end{gathered}\tag{8}
\end{equation}

\noindent where $R$ is the rotation from voxel to patient axes and $\varepsilon $ bounds the smallest variance from below. For a uniformly occupied cell, (8) reduces to the isotropic Gaussian of CTBakeGS up to the term in $\varepsilon $. A cell crossed by a surface yields a disc aligned with the surface. A cell crossed by a thin vessel yields a rod, and both are displaced toward the material. Re-estimating $m_{i,k}$ and $N_{i,k}$ in every phase enables the splat to follow the interface that moves within the cell. The centroid and the six independent entries of $N$ are quantized to 8 bits.

Equation (8) changes the footprint of a splat but not its opacity. The opacity of (3) is calibrated for the isotropic Gaussian of the cell, whose footprint has the area 2$\pi \sigma _i^{2}$ (Section 3.1). A disc or a rod covers a smaller area on the screen from most directions; therefore, with the opacity unchanged, material that partially fills its cells is rendered too faint.

The footprint of a Gaussian with covariance $\sigma ^{2}N$, seen along the unit direction $d$, has an area proportional to $\sigma^{2}\,(d^{\top}\operatorname{adj}(N)\,d)^{1/2}$, where adj denotes the adjugate. We define the mean projected area of splat $i$ in phase $k$ relative to the isotropic Gaussian as

\begin{equation}
g_{i,k} = \frac{1}{4\pi} \int_{S^{2}} \sqrt{\,d^{\top} \operatorname{adj}\bigl(N_{i,k}\bigr)\, d\,}\;\mathrm{d}d \tag{9}
\end{equation}

\noindent which equals 1 for $N=I$, and use it to divide the optical depth of the splat,

\begin{equation}
\alpha_{i,k} \;\leftarrow\; 1 - \bigl(1 - \alpha_{i,k}\bigr)^{1/g_{i,k}} \tag{10}
\end{equation}

Equation (10) restores the calibration of Section 3.1 for the mean footprint area 2$\pi \sigma _i^{2}$ $g_{i,k}$, so a change of shape redistributes the contribution of a cell without changing its amount. It raises the opacity of a splat that (8) has made smaller and lowers that of a splat that the term in $\varepsilon $ has made larger. We use the mean over directions and not the area in the current view, so that the opacity remains a property of the splat and the renderer of (1) needs no change. The integral in (9) is evaluated once per splat and phase over a fixed set of directions; it adds no bake pass, no stored attribute, and no free parameter.

\subsection{View-Independent Shading}
The reference renderer turns the gradient normal toward the viewer and adds a specular term, whereas the bake has no viewer. Turning the normal toward one fixed direction, as the implementation of CTBakeGS does, is only appropriate for viewers on that side: a surface that faces away from the assumed viewer is shaded with its inward normal, as if lit from within the material, and this color is retained for every viewer.

We shade every sample with the normal that points toward lower CT values,

\begin{equation}
\hat n(x) = -\,\frac{\nabla V_k(x)}{\lVert \nabla V_k(x) \rVert} \tag{11}
\end{equation}

\noindent without turning it. The color of a surface is thus baked as it appears from outside the material. For a surface that can only be observed from its low-density side, which holds for every viewer of bone or the body surface, (11) coincides with the viewer-facing normal of the reference, and the baked color is exact in this respect for all viewpoints. The same normal is used for the unshadowed color in Section 3.6.

The specular term has no view-independent counterpart, since a highlight moves over a surface with the viewer. We therefore restrict the illumination model in the bake and in the reference alike to diffuse reflection of the key light and the sky dome.

\subsection{Temporal Reconstruction}
The stored tuples describe the $K$ phases, and playback requires the times between them. For a time $t\in$ $[0,K)$, let $a=$ $\lfloor t\rfloor$, $b=(a+1) \bmod K$ and $f=t-a$. All components of the attribute tuple (5) are interpolated linearly:

\begin{equation}
\theta_i(t) = (1 - f)\,\theta_{i,a} + f\,\theta_{i,b} \tag{12}
\end{equation}

As (12) is a convex combination, the interpolated covariance is positive semi-definite and the interpolated opacity stays in the range [0, 1]; no re-normalization is needed. For a non-periodic series, $t$ is clamped to $[0,K-1]$.

The tuples of all phases reside on the GPU as array textures with one layer per phase and one texel per splat. The vertex shader fetches layers a and b and evaluates (12), after which rendering proceeds according to (1). Therefore, advancing $t$ requires neither an upload nor per-splat work on the CPU other than the depth sort common to all splatting renderers.

Equation (12) reconstructs sub-cell motion through the interpolation of $\mu $ and $\Sigma $. An interface that travels over several cells between two consecutive phases is reconstructed as a cross-fade between its two positions. Section 3.8 describes a variant for this regime.

\subsection{Cut Planes}
A cut plane with unit normal $n$ and offset $d$ removes the half-space $n^{\top}x < d$. For baked splats, this raises two problems: a splat that straddles the plane must be truncated rather than kept or entirely discarded, and the newly visible splats carry colors baked in the shadow of the removed material.

\textbf{Exact truncation.} We adopt the closed-form half-space truncation of XClipGS \cite{Gao2026}, which acts at rendering time and is therefore independent of how the Gaussians were obtained. Under the affine approximation of (1), the image-plane offset p $-$ $\hat{\mu}_i$ and the signed distance $\delta $ = $n^{\top}$x $-$ d of a point of the Gaussian are jointly Gaussian, with $A_i$ the covariance of the offset, $b_i$ its covariance with $\delta $ and $n^{\top}\Sigma _i$ n the variance of $\delta $. Conditioning on the pixel yields the fraction of the splat on the retained side:

\begin{equation}
\begin{gathered}
G_i(p) = \Phi\!\left( \frac{n^{\top}\mu_i - d + b_i^{\top} A_i^{-1} (p - \hat\mu_i)}{s_i} \right) \\ s_i^{2} = n^{\top}\Sigma_i\, n - b_i^{\top} A_i^{-1} b_i
\end{gathered}\tag{13}
\end{equation}

\noindent where $\Phi $ is the standard normal distribution function. Multiplying $w_i$(p) in (1) by $G_i$(p) draws a straddling splat as its part behind the plane so that the cut edge is resolved at the resolution of the image rather than that of the splats.

\textbf{Cut color.} For the second problem, we bake, per phase, an additional color with the light volume replaced by non-occluded illumination $\Lambda ^\circ$,

\begin{equation}
c^{\circ}_{i,k} = \mathcal{B}_{c}\bigl(V_k,\, T,\, \Lambda^{\circ};\; x_i,\, h_i\bigr) \tag{14}
\end{equation}

\noindent where $B_c$ denotes the color output of (2). At rendering time, the color of a splat is blended toward c$^\circ$ according to the depth $\delta _i$ of its near edge behind the plane,

\begin{equation}
\begin{gathered}
\delta_i = \max\Bigl(0,\; n^{\top}\mu_i - d - \beta\,\sqrt{n^{\top}\Sigma_i\, n} \Bigr) \\ \tilde c_i = \bigl(1 - e^{-\delta_i / D}\bigr)\, c_i + e^{-\delta_i / D}\, c^{\circ}_i
\end{gathered}\tag{15}
\end{equation}

\noindent with the falloff distance D. The square root is the standard deviation of the splat along the plane normal. The splats on the cut face appear unshadowed, and the baked illumination returns with depth. Measuring the depth at the near edge, rather than at the center, prevents large splats that intersect the plane from retaining their shadowed color. Evaluated at rendering time, (15) enables the plane to move interactively without re-baking at the cost of one bake pass and three bytes per splat and phase. $D$ is a display setting; one value serves all the data (Table S2), and Section 5.5 reports how the results depend on it.

\subsection{Faint Splats}
The conventions of splatting presuppose an image formed by a few, nearly opaque Gaussians per pixel, and a classified volume violates this wherever $T$ assigns a low extinction. A translucent region is then a sparse set of splats at the retention opacity $\alpha _{0}$, and a pixel receives many small contributions. Standard rasterizers skip a fragment whose contribution $w_i(p)$ falls below 1/255 \cite{Kerbl2023}, and web viewers usually accumulate color into a render target with 8 bits per channel. For a splat at opacity $\alpha _{0}$, only the center of the footprint passes this cutoff. The skipped tails darken translucent regions, and more so when the anti-aliasing compensation of the renderer \cite{Yu2024} lowers the opacity of splats that are small on screen, and when (12) interpolates a splat that is retained in only one of two neighboring phases. We therefore lower the cutoff to $\alpha_{\min}$ and accumulate in a 16-bit floating-point target. Both changes concern rendering only. The stochastic retention itself is unchanged. Therefore, a translucent region remains a sparse set of splats and shows grain at close range \cite{Fukuda2026}.

\subsection{Lagrangian Variant}
When a displacement field is available, the shared set can instead be advected with the anatomy. Let $u_k(x)$ be the displacement that maps a point of a reference phase $r$ to its position in phase $k$, obtained, for instance, by deformable registration. The support of splat $i$ in phase $k$ becomes

\begin{equation}
\begin{gathered}
x_{i,k} = x_i + u_k(x_i) \\ h_{i,k} = h_i \,\Bigl[\operatorname{clamp}\bigl(\det\bigl(I + \nabla u_k(x_i)\bigr),\, J_{\min},\, J_{\max}\bigr)\Bigr]^{1/3}
\end{gathered}\tag{16}
\end{equation}

\noindent and (3), (7) to (10), and (14) are evaluated on the displaced cell. The mean then varies between phases by the displacement itself, and (12) translates an interface instead of cross-fading it. The field enters the conversion only. The stored representation and the renderer are those of the Eulerian set. The field is defined from the reference phase, so the cells of this variant are those of that phase. We treat the field as an optional input and not as part of the method. Its errors are transferred to the positions of the splats, and displaced cells no longer tile the domain where the deformation is not volume-preserving.

\subsection{Complexity and Implementation}
The partition is computed once, after one pass over the $K$ volumes for the envelope (6). Each phase then requires one light volume computation and five bake passes over the $n$ cells, one for (3), one for (14), and three for (7); (10) and (11) require no additional passes. The conversion time is thus linear in $K$ and n, with no iteration.

A splat stores its reference mean and scale once (16 bytes) and, per phase, color and opacity (4 bytes), cut color (3) and shape (6), plus, for every phase after the first, the offset of the mean and the scale ratio (7 bytes):

\begin{equation}
B(m, K) = m\,\bigl[\,16 + 13\,K + 7\,(K-1)\,\bigr] \ \text{bytes} \tag{17}
\end{equation}

A frame costs one splatting pass over m Gaussians, two texture fetches per attribute for (12), and (13) and (15) when a cut plane is active. The converter and viewer are single WebGL 2 HTML files that run in a current browser without installation; the CT data do not leave the device. Table S2 of the supplementary material lists every parameter with the value used in the experiments; no parameter is set per case or per transfer function.

\section{Experimental Design}
The experiments ask (Q1) whether one shared set reproduces the phases as well as per-phase conversion, (Q2) what each part of the conversion contributes, (Q3) how faithful and uniform the reconstruction between phases is, and (Q4) when moving the splats with a registration field is better than keeping them in place.

\subsection{Data}
All data are publicly available 4D CT series with ten phases per cycle (Table 1).

\begin{table*}[!tbp]
\centering
\caption{Data. All series have ten phases per cycle.}
\label{tab:I}
\footnotesize
\setlength{\tabcolsep}{3.5pt}
\begin{tabularx}{\textwidth}{XlllllX}
\toprule
Data set & Motion & Cases & Voxels & Voxel size (mm) & Displacement field & Landmarks \\
\midrule
POPI-model \cite{Vandemeulebroucke2007} & Respiratory & 1 & 482 $\times$ 360 $\times$ 141 & 0.98 $\times$ 0.98 $\times$ 2.0 & Included in the data & 40 per phase \\
DIR-Validation \cite{Vandemeulebroucke2011} & Respiratory & 6 & 512 $\times$ 512 $\times$ 139--187 & 0.78--1.17 in plane, 2.0 & Computed (Sec. 4.2) & 100--113; all phases (cases 1--3) or phases 00 and 50 (cases 4--6) \\
Cardiac CT, truncal valve \cite{Lasso2022} & Cardiac & 1 & 512 $\times$ 391 $\times$ 218 & 0.60 $\times$ 0.60 $\times$ 0.70 & Computed (Sec. 4.2) & None \\
\bottomrule
\end{tabularx}
\end{table*}

The cardiac series is contrast-enhanced and comprises 20 frames, of which every second frame was used. Every case was rendered using four transfer functions, from opaque to translucent, with the same settings and illumination for all cases. Bone shows only bone and, in the cardiac series, the contrast-filled chambers and vessels. Skin and bone renders semi-transparently, and the chest wall partly occludes the organs. Lung with vessels shows an opaque body surface enclosing the lung vessels, which is informative mainly when cut. Air is a narrow window ($-$791 to $-$594 HU) with a peak opacity of 0.02 that shows the aerated parenchyma as a translucent volume.

\subsection{Preprocessing and Registration}
The DICOM series was converted to the input container using a script released with this study. Slices were ordered along the slice normal, rescaled to Hounsfield units, and clipped to [$-$1024, 3071] without resampling or cropping. Where a data set includes no displacement field, the field from the reference phase to every other phase was computed with elastix \cite{Klein2010} using a B-spline transform. The field settings and the accuracy are given in the supplementary material. The reference phase was the first phase of the series, or the second for the POPI-model, to which its displacement field refers. Registration was used only for the Lagrangian variant.

\subsection{Factors and Conditions}
Table 2 lists the converted conditions. Each removes one part of the method or replaces it with its predecessor; the factors are not fully crossed (Table S3). Optimized dynamic Gaussians (Section 2.3) were not included, as they would need path-traced views of every phase and training for every data set. Comparisons are performed with the two alternatives that, like the proposed conversion, use the volumes alone.

\begin{table*}[!tbp]
\centering
\caption{Converted conditions. $M$: target number of splats. Between phases: how a time point between two phases is shown. Tests: the section that describes the part removed or replaced. Answers: the question addressed, Q1 fidelity of the shared set, Q2 contribution of each part, Q3 reconstruction between phases, Q4 fixed or moved splats.}
\label{tab:II}
\footnotesize
\setlength{\tabcolsep}{3.5pt}
\begin{tabularx}{\textwidth}{lXllll}
\toprule
Condition & Differs from the proposed conversion in & $M$ & Between phases & Tests & Answers \\
\midrule
Proposed & --- & 1, 2, 3 $\times$ $10^{6}$ & Interpolated & --- & --- \\
No moments & Isotropic splats at the cell center & 3 $\times$ $10^{6}$ & Interpolated & 3.3 & Q2 \\
No opacity correction & Opacity of (3) kept for shaped splats & 3 $\times$ $10^{6}$ & Interpolated & 3.3 & Q2 \\
Fixed-view normal & Shading normal turned toward one fixed direction & 3 $\times$ $10^{6}$ & Interpolated & 3.4 & Q2 \\
No cut color & Shadowed color on the cut face & 3 $\times$ $10^{6}$ & Interpolated & 3.6 & Q2 \\
One-phase partition & Cells from the reference phase alone & 3 $\times$ $10^{6}$ & Interpolated & 3.2 & Q2 \\
Plain & No moments, no cut color & 1, 2, 3 $\times$ $10^{6}$ & Interpolated & 3.2 & Q1, Q2 \\
Separate per phase & Re-partitioned in each phase; no moments, no cut color & 3 $\times$ $10^{6}$ & Switched & 3.2 & Q1, Q3 \\
Moved by registration & Support moved by (16); cells from the reference phase & 3 $\times$ $10^{6}$ & Interpolated & 3.8 & Q4 \\
Moved by registration, plain & As above; no moments, no cut color & 3 $\times$ $10^{6}$ & Interpolated & 3.8 & Q4 \\
\bottomrule
\end{tabularx}
\end{table*}

Separate conversion applies the single-volume conversion, with the shading discussed in Section 3.4, to every phase independently and displays the nearest phase. Comparing it with the plain condition, which carries the same per-splat attributes, isolates the effect of sharing the support. All conditions were converted at the same target $M$; the number of kept splats differed between them (Section 5.1). Settings applied at rendering time, namely the falloff distance $D$ (6--150 mm), fragment cutoff, and truncation by splat center, were evaluated on the proposed conversion at $M$ = 3 $\times$ $10^{6}$ without re-baking.

\subsection{Reference Images and Views}
The reference for every phase and view was the converged photorealistic volume rendering of that phase under the same transfer function and diffuse illumination. This was obtained as in \cite{Fukuda2026} by averaging 128 jittered frames of the progressive renderer at 800 $\times$ 800 pixels with a vertical field of view of 30$^\circ$ on a black background. The interactive volume renderer of the same application was evaluated against this reference as the upper bound for real-time rendering.

Each phase was rendered from 21 views in five classes: nine wide views on an orbit around the volume; 4$\times$ close-ups of wide views 0, 4, and 8 at a quarter of the distance, and the same close-ups rotated by 180$^\circ$ about the vertical axis. Cut views were taken from the front rotated by $-$35$^\circ$, 0$^\circ$ and 35$^\circ$, with a plane through the center of the volume fixed in space, at full distance (cut views) and at 0.4 of it (zoomed cut views). Close-ups were placed on both sides of the volume because the fixed direction assumed by the predecessor of (11) lay on the side of the first three, and a comparison from that side alone would have favored it.

\subsection{Outcome Measures}
\textbf{Fidelity at the phases.} PSNR, PSNR restricted to the foreground (pixels whose brightest channel exceeded 3/255 in the reference or rendering) and SSIM \cite{Wang2004} were averaged over views and phases within each view class. The ratio of the summed image intensity of the rendering to that of the reference separated the global brightness error from the structural error.

\textbf{Fidelity between phases.} Phase $k$ was rendered without its own attributes, either interpolated halfway between phases $k-s$ and $k+s$ or held at phase $k-s$, for $s\in$ $\{1,3\}$, and compared with the reference $R_k$. Most pixels were static; therefore, the error was evaluated on the set of moving pixels

\begin{equation}
\mathcal{M}_{k,s} = \bigl\{p : \max_{a,b} \bigl\lVert R_a(p) - R_b(p) \bigr\rVert_{\infty} > \tfrac{12}{255},\; a,b\in\{k{-}s,k,k{+}s\}\bigr\} \tag{18}
\end{equation}

We report PSNR over $M_{k,s}$. PSNR tolerates the blur of a cross-fade; therefore, we also report the edge-energy ratio

\begin{equation}
E_{k,s} = \frac{\sum_{p \in \mathcal{M}_{k,s}} \lVert \nabla Y[\hat I_{k,s}](p) \rVert_{1}}{\sum_{p \in \mathcal{M}_{k,s}} \lVert \nabla Y[I_{k}](p) \rVert_{1}} \tag{19}
\end{equation}

\noindent where $Y$ is the luminance, $\hat I_{k,s}$ the reconstructed frame and $I_k$ the rendering of phase $k$ using the same conversion; $E=1$ indicates no sharpness loss. Three wide views and one view of each other class were used.

\textbf{Temporal uniformity.} One cycle was rendered in quarter-phase steps from two viewpoints. With $d_{j,l}$, $l=1,\ldots,4$, the mean absolute difference between consecutive frames within phase interval $j$,

\begin{equation}
U = \frac{1}{K} \sum_{j} \frac{\max_{l} d_{j,l}}{\tfrac{1}{4}\sum_{l} d_{j,l}} \tag{20}
\end{equation}

$U=1$ when the change is spread evenly over the interval, and $U=4$ when it occurs in one step, as for switching; $U$ does not depend on the speed of the anatomical motion.

\textbf{Cost.} We measured the conversion time, with the shares of the cut-color and moment passes, and the frame rate at 800 $\times$ 800 pixels with one phase held and during playback, and calculated the uncompressed size using (17). Conversion time was the wall-clock time for one run. All measurements were performed on a computer with an Intel Core Ultra 9 285K processor, 64 GB of memory, and an NVIDIA GeForce RTX 5090 graphics card (32 GB) running Windows 11 and Google Chrome 157.0.8103.79.

\textbf{Statistics.} Differences between the conditions were paired by data set. For each comparison and transfer function, Table S4 reports the mean difference over the eight data sets with a 95\% confidence interval from the t distribution, and a paired t-test with Holm's correction within each subsection of Section 5.

\section{Results}
Unless stated otherwise, values are the foreground PSNR averaged over the views of a class and then over the eight data sets, and conditions with a cut color use $D$ = 30 mm, the value fixed before the runs. For scale, neighboring phases of the reference agree with each other to 28.6--33.3 dB (bone to lung with vessels). The real-time view of the volume renderer reached 40.0 dB against the converged reference. The intervals in parentheses are 95\% confidence intervals over the eight data sets. All paired comparisons are listed in Table S4.

\subsection{Fidelity of the Shared Set (Q1)}
\begin{table}[!tbp]
\centering
\caption{Foreground PSNR (dB) of the proposed conversion and the two alternatives, 3 $\times$ $10^{6}$ target, mean over eight data sets. Separate: separate conversion per phase; Moved: moved by registration; 4$\times$ and Opp.\ 4$\times$: close-ups from the side of the wide views and from the opposite side.}
\label{tab:III}
\footnotesize
\setlength{\tabcolsep}{3.5pt}
\begin{tabular}{llllll}
\toprule
TF & Condition & Wide & 4$\times$ & Opp.\ 4$\times$ & Cut \\
\midrule
Air & Proposed & 32.26 & 32.52 & 29.67 & 34.96 \\
 & Separate & 32.03 & 31.33 & 28.41 & 34.88 \\
 & Moved & 31.97 & 32.05 & 29.48 & 34.29 \\
Lung+v. & Proposed & 28.51 & 31.83 & 34.47 & 21.03 \\
 & Separate & 26.81 & 30.53 & 34.12 & 13.69 \\
 & Moved & 28.19 & 31.85 & 35.11 & 20.87 \\
Skin+bone & Proposed & 29.87 & 29.73 & 31.79 & 21.52 \\
 & Separate & 28.24 & 28.85 & 31.40 & 15.45 \\
 & Moved & 29.60 & 29.74 & 31.90 & 21.34 \\
Bone & Proposed & 26.75 & 27.27 & 28.02 & 25.05 \\
 & Separate & 26.00 & 26.72 & 27.49 & 22.33 \\
 & Moved & 26.88 & 27.51 & 28.82 & 24.97 \\
\bottomrule
\end{tabular}
\end{table}

Sharing the splats caused little loss of fidelity at the phases themselves (Fig. 3). The plain condition, which shares the splats but carries the same per-splat attributes as separate conversion, was 0.03--0.14 dB below separate conversion in wide views for air, lung with vessels, and skin and bone. It was 0.99 dB below it for bone, where the shared set kept fewer splats (0.82 $\times$ $10^{6}$ against up to 1.09 $\times$ $10^{6}$ per phase); in cut views, the difference was 0.00--0.10 dB (0.58 dB for bone). The sub-cell moments and the cut color more than compensated for this (Table 3, Fig. 4a, b). In wide views, the proposed conversion exceeded separate conversion by 1.71 (1.29--2.12), 1.63 (1.08--2.19), and 0.75 dB (0.36--1.14) for the lung with vessels, skin and bone, and bone, respectively, in all eight data sets for each, and by 0.23 dB for air (1.19 dB in the 4$\times$ close-ups, in seven of eight data sets). In cut views, the gain reached 7.34 dB (6.53--8.15) for the lung with vessels and 6.07 dB (4.49--7.65) for skin and bone (7.66 and 5.92 dB in the zoomed cut views). Neither part depends on sharing, and both can be added to separate conversion; sharing itself provides a common identity for the splats over the cycle, which matters between the phases (Section 5.3). The proposed conversion achieved a wide-view SSIM of 0.96--0.98.

\begin{figure*}[!tbp]
\centering
\includegraphics[width=1\textwidth]{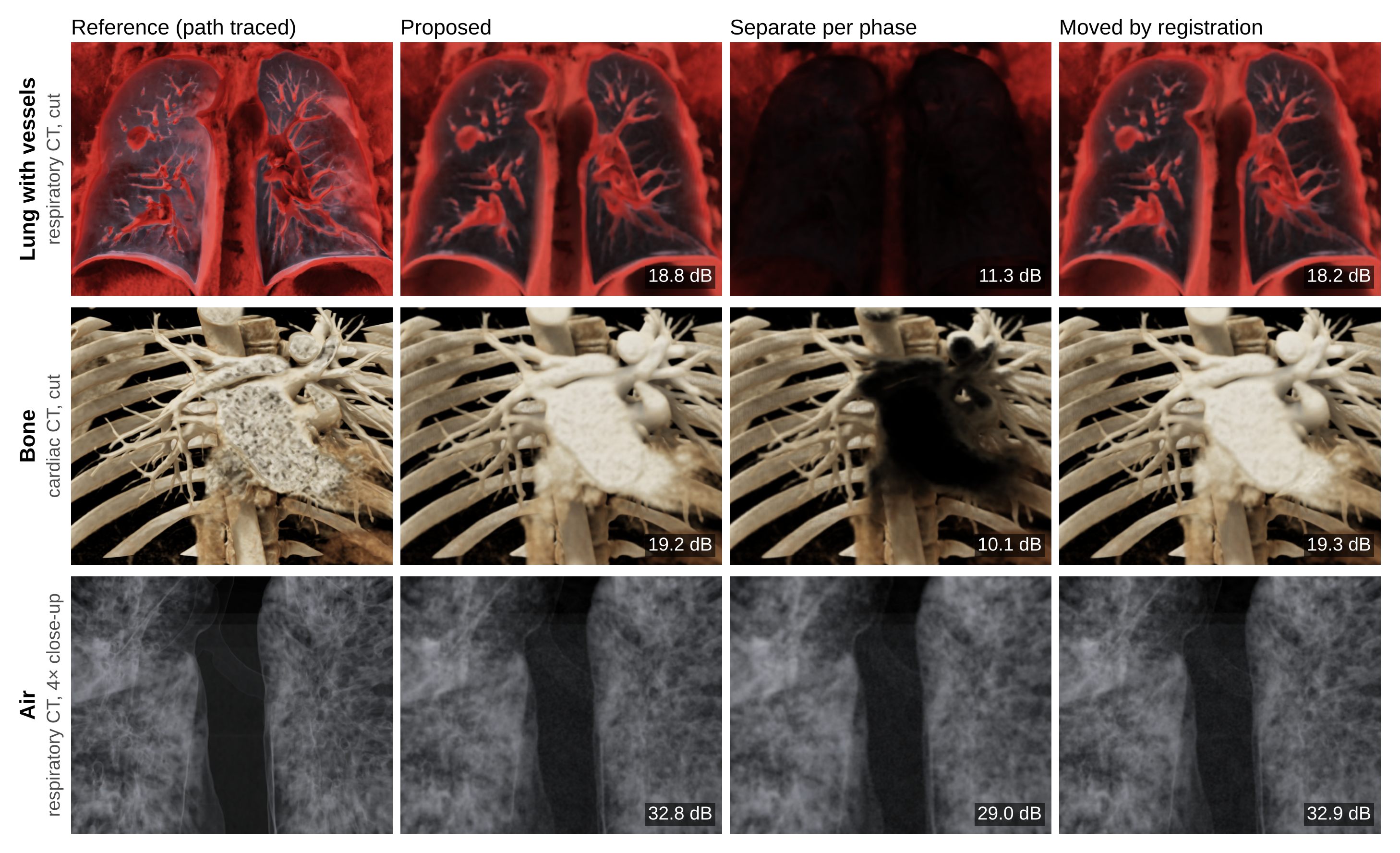}
\caption{Path-traced reference and the three conversions at phase 5 (3 $\times$ $10^{6}$ target). Numbers give the foreground PSNR of each image against the reference. Top and middle, lung with vessels (respiratory CT, DIR-Validation case 1) and bone (cardiac CT) with a cut plane ($D$ = 30 mm): separate conversion per phase has no cut color, so the material that the cut exposes keeps the shadow of the removed material. Bottom, air in a 4$\times$ close-up of the same respiratory CT, where separate conversion is 3.8 dB lower. Splats moved by registration give images close to those of the proposed conversion.}
\label{fig:qual}
\end{figure*}

\begin{figure*}[!tbp]
\centering
\includegraphics[width=1\textwidth]{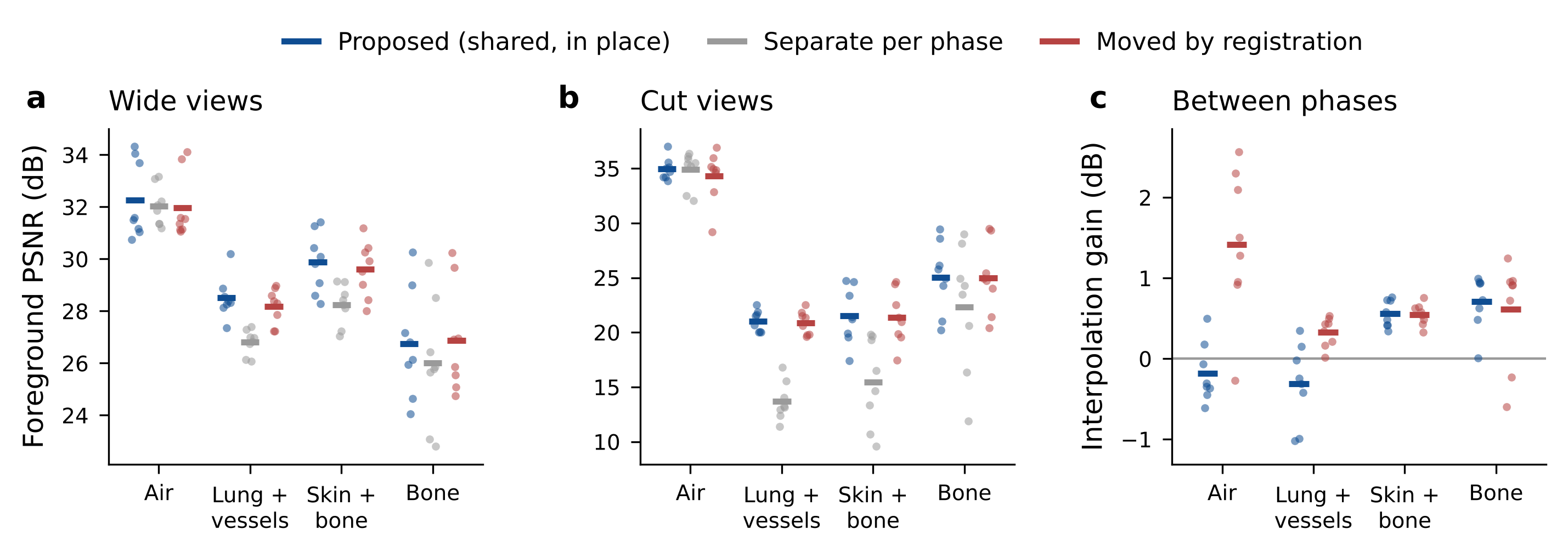}
\caption{Quantitative results of the 32 runs (eight data sets $\times$ four transfer functions). Points are data sets and horizontal bars their mean. (a) Foreground PSNR of the wide views and (b) of the cut views for the proposed conversion, separate conversion per phase and splats moved by registration. (c) Gain from interpolation between phases: PSNR on the moving pixels of the halfway interpolation minus that of holding the previous phase (one phase left out).}
\label{fig:quant}
\end{figure*}

\subsection{Contribution of Each Part (Q2)}
Table S5 lists the contribution of each component. The sub-cell moments improved every transfer function: by 1.7--1.9 dB in wide views except for air, and for bone in every view class and every data set. Using the outward normal improved wide views by 0.9--1.8 dB and close-ups from the side opposite the fixed direction of the earlier bake by up to 2.9 dB but reduced the 4$\times$ close-ups of lung with vessels by 0.66 dB and those of skin and bone by 0.24 dB. The cut color improved cut views by 7.3 and 6.0 dB for lung with vessels and skin and bone, respectively, and left all other views unchanged. For bone, its gain of 2.5 dB varied widely between data sets (0.0--4.9) and was not significant after correction. Outside cut views, the opacity correction improved lung with vessels and skin and bone by 0.3--1.7 dB and cost bone 0.1--0.3 dB. For air, it improved wide views but cost the close-ups 0.35--0.39 dB. The partition from all phases mattered for air, where the reference phase alone lost 1.4--2.4 dB in all eight data sets, although by amounts that varied widely. For bone, the reference phase alone was 0.2--0.5 dB better, with 1.29 $\times$ $10^{6}$ splats against 0.82 $\times$ $10^{6}$.

With more splats, the fidelity increased for every condition: from 1 $\times$ $10^{6}$ to 3 $\times$ $10^{6}$, wide views gained 1.3--1.8 dB for the proposed conversion. The moments and cut color kept their advantage at every target for the three transfer functions with surfaces (1.6--2.4 dB in wide views); for air at 1 $\times$ $10^{6}$, the plain conversion was superior by 0.4 dB in wide views.

\subsection{Between the Phases (Q3)}
For skin and bone and for bone, interpolation brought an intermediate time closer to the reference than holding the previous phase (Fig. 4c; Table S6), by 0.56 dB (0.42--0.70) and 0.71 dB (0.43--0.99), respectively, at $s=1$, in all eight data sets, and the interpolated frames were as sharp as the phases themselves (edge-energy ratio 0.94--0.98). For air and the lung with vessels, interpolation was 0.2--0.7 dB worse than holding, and for air, the edge ratio dropped to 0.81: two translucent layers at different positions were blended instead of one layer being moved. Playback was uniform within each phase interval for all conditions that share splats ($U$ = 1.05--1.25), whereas separate conversion concentrated all change in one step ($U$ = 4.0). Supplementary Video 1 shows a converted set played back in a web browser.

\subsection{Eulerian and Lagrangian Supports (Q4)}
Moving the shared set with the registration field gave the same fidelity at the phases as keeping it in place (within 0.33 dB in wide views; Table 3). Its advantage lies between the phases for air: interpolation of the moved set was 1.48 dB (0.81--2.16) better than that of the fixed set at $s=1$ (all eight data sets), with an edge ratio of 0.94. For the other three transfer functions, the two supports interpolated equally well at $s=1$ (within 0.3 dB; Table S6). The moved set, whose cells come from the reference phase and which kept more splats for bone (1.27 $\times$ $10^{6}$ against 0.82 $\times$ $10^{6}$), was also better in the opposite-side close-ups of bone (0.80 dB) and of the lung with vessels (0.65 dB), but it requires a registration of every phase to the reference.

\subsection{Cut Planes}
Exact truncation changed only the pixels along the cut edge (0.1--0.5\% of the image), where it was 1.0--2.7 dB closer to the reference than clipping by the splat center (supplementary material).

Table S7 shows the loss in the cut and zoomed cut views at each falloff distance $D$. Too short a distance leaves surfaces just behind the plane in the shadow of the removed material; too long a distance removes the shadows that the reference maintains. The lung with vessels and skin and bone preferred 45--60 mm and bone 20--30 mm, whereas air was insensitive to the distance. One value for all data, 45 mm, lost 0.27 dB on average and 1.28 dB at most, against 0.67 and 2.72 dB at 30 mm; the released converter uses this value. At 45 mm, the cut views of the proposed conversion reached 35.09, 21.71, 22.36 and 24.85 dB for air, lung with vessels, skin and bone, and bone, respectively. Even at the best distance, the cut views remained the weakest class for the lung with vessels and for skin and bone (Section 6.2); at 30 mm, their cut views were 5--7\% darker than the reference.

\subsection{Faint Splats}
Drawing with the cutoff of standard 3DGS rasterizers (1/255) instead of 2 $\times$ $10^{-4}$ lowered wide views by 10.1 dB for air, 4.4 dB for skin and bone, and 0.4 dB for bone, leaving lung with vessels unchanged. The lower cutoff caused no loss in the frame rate.

\subsection{Cost}
\begin{table*}[!tbp]
\centering
\caption{Size, conversion time and frame rate of the proposed conversion (3 $\times$ $10^{6}$ target, ten phases), mean over eight data sets, measured on an NVIDIA GeForce RTX 5090 at 800 $\times$ 800 pixels.}
\label{tab:IV}
\footnotesize
\setlength{\tabcolsep}{3.5pt}
\begin{tabularx}{\textwidth}{llllXX}
\toprule
Transfer function & Splats ($10^{6}$) & Conversion (s) & Size before compression (MB) & Size relative to the 4D CT (median) & Frame rate held / playing (fps) \\
\midrule
Air & 1.56 & 211 & 326 & 0.35 & 105 / 105 \\
Lung with vessels & 2.33 & 215 & 487 & 0.60 & 66 / 67 \\
Skin and bone & 2.92 & 218 & 609 & 0.74 & 53 / 54 \\
Bone & 0.82 & 208 & 170 & 0.17 & 215 / 210 \\
\bottomrule
\end{tabularx}
\end{table*}

The conversion of ten phases took 187--238 s (Table 4), of which the sub-cell moments took approximately 103 s, and the cut color took approximately 33 s. The stored size (17) is 20.9 bytes per splat and phase, approximately the same as a separate conversion with the same quantization (20 bytes), because the moments and cut color use the space that shared positions save; of the 20.9 bytes, the shape and cut color take 9. Relative to the 16-bit 4D CT, the files were 0.11--1.22 times as large (median 0.53) and exceeded the CT only where the splats outnumbered about one-tenth of the voxels. With the camera turned at every frame, the frame rates at 800 $\times$ 800 pixels were 53--215 fps, the same with a phase held as during playback (Section 3.5). With the camera held still, one cardiac set (1.69 $\times$ $10^{6}$ splats) also played at 194 fps on a 2024 laptop (Apple M4 Max) and 44 fps on a 2018 desktop (NVIDIA GeForce GTX 1050 Ti).

\section{Discussion}
\subsection{When to Keep the Splats in Place}
At the phases, fixed splats are as accurate as splats moved by registration; therefore, registration adds nothing there. Between phases, the choice depends on the transfer function. For skin and bone and for bone, the moving surfaces are opaque and remain within the cells they occupy; the per-phase attributes of the fixed splats track them, and interpolation improves the intermediate frames. For air, the translucent content moves through the cells, and interpolating the fixed splats blends two layers instead of moving one; thus, the moved set interpolates better (by 1.48 dB). For lung with vessels, neither support outperformed holding the previous phase (Table S6). Therefore, fixed splats are preferred when the moving surfaces are opaque, and need no registration. For a translucent material that moves by more than one cell between phases, the Lagrangian variant presented in Section 3.8 is superior between the phases provided reliable registration exists.

\subsection{Limitations}
Between the phases, translucent material that moves by more than one cell is cross-faded rather than moved (Section 6.1). Cut views remain the weakest class for lung with vessels and skin and bone. The cut color corrects material near the plane, but material farther behind it, newly exposed to light, retains the pre-cut shadow. Relighting for every plane would remove this error. Sub-cell textures, such as image noise in contrast-filled blood on a cut face, are averaged within the cell (Fig. 3), and the splats carry 50--77\% of the fine detail of the reference. However, this fine error accounts for only 16--33\% of the cut-view error; 45--62\% varies smoothly across the image, with splats near the cut face too bright and those farther behind too dark (Fig. S1, Table S8). One falloff distance served all data, although bone prefers a shorter one. The baked color is diffuse and view-independent; therefore, specular highlights are not reproduced, as in CTBakeGS \cite{Fukuda2026}. A surface seen from its high-density side, such as the lung under the air transfer function, is shaded with the normal of its other side (Section 3.4). The splats require a renderer that draws contributions down to an opacity of 2 $\times$ $10^{-4}$; standard rasterizers with a cutoff of 1/255 lose up to 10 dB for air (Section 5.6). For bone, sharing the splats costs 1.0 dB at the phases; a partition from the reference phase alone is 0.2--0.5 dB better than one from all phases. At the same target, the partition from all phases spreads a similar number of cells over every position that bone occupies during the cycle: its cells were larger (1.46 against 1.23 voxels on average) and fewer splats were kept (0.82 against 1.29 $\times$ $10^{6}$; Table S9). Why the opacity correction lowers the fidelity of the close-ups of air has not been established.

As the transfer function and the light are baked in, changing them requires a new conversion. The splats therefore suit viewing with preset transfer functions rather than interactive windowing. The stored size grows linearly with the number of phases, so a series of 20 phases doubles it. It can exceed that of the 4D CT for small volumes, as the similarity of consecutive phases is not yet exploited for compression. Consequently, devices with limited graphics memory may not accommodate the largest sets. The evaluation covers eight data sets, seven of the thorax from two collections and one of the heart, with four transfer functions fixed in advance. Fidelity is measured against path-traced references of the same renderer. Whether splats support clinical or educational tasks more effectively than videos or volume renderers remains to be determined.

\section{Conclusion}
A 4D CT scan can be converted into a single set of Gaussian splats that serve all of its phases without training or registration. Fixed positions with per-phase attributes provide continuous playback in a web browser, sub-cell moments follow sub-cell motion, and a second color corrects the faces exposed by a cut plane. Moving the splats remains more effective for translucent material between phases. Combining the two supports according to local motion is, therefore, a direction for future work, together with view-dependent color, relighting for each cut plane, and compression across phases.

\section*{Declarations}
\noindent\textbf{Acknowledgments.} Not applicable.

\noindent\textbf{Competing interests.} The authors declare that they have no competing interests.

\noindent\textbf{Ethics approval and consent to participate.} Not applicable. The study used only publicly available, de-identified 4D CT data from the POPI-model \cite{Vandemeulebroucke2007}, the DIR-Validation data \cite{Vandemeulebroucke2011} and the SlicerHeart sample data \cite{Lasso2022}. Consent for publication: not applicable.

\noindent\textbf{Data availability.} The 4D CT data are available from their original sources \cite{Vandemeulebroucke2007,Vandemeulebroucke2011,Lasso2022}. Converted splat sets are not distributed. The evaluation outputs are available from the corresponding author on reasonable request.

\noindent\textbf{Code availability.} The converter and the viewer are released as single HTML files, with the evaluation scripts, at \url{https://github.com/BocchiSlice/4D-CTBakeGS}.

\noindent\textbf{Author contributions.} H.F.: conceptualization, methodology, software, validation, formal analysis, investigation, data curation, visualization, writing (original draft, review and editing). T.H.: supervision, writing (review and editing). Both authors approved the final manuscript.

\noindent\textbf{Use of AI.} The software code was written with help from an AI model (Claude Opus 5.5, Anthropic). AI models (Claude Opus 5.5 and Claude Fable 5.2, Anthropic) helped draft, edit, and translate the manuscript. The authors reviewed and tested all code and text and take responsibility for the content.

\IfFileExists{supplementary.pdf}{\clearpage

\section*{Supplementary material}

# Supplementary material for “4D-CTBakeGS: Baking Photorealistic 4D CT into Eulerian Gaussian Splats”


Haruki Fukuda and Tadashi Hosoya


Tables S1–S9, Fig. S1 and the registration settings referred to in the main text; Supplementary Video 1 is provided as a separate file. Section and equation numbers refer to the main text; reference numbers refer to its bibliography.

Table S1: Notation.

| Symbol | Meaning |
| --- | --- |
| K; k; r | Number of phases; phase index; reference phase (Lagrangian variant only) |
| $V_k$; T; L | Volume of phase k; transfer function; illumination |
| $\tau_k$(x) | Extinction coefficient T assigns to $V_k$ at x |
| n; m | Number of cells of the shared partition; number of splats kept |
| $x_i$; $h_i$; $\sigma_i$ | Center and edge length of cell i; standard deviation of its isotropic Gaussian |
| $\xi \in [-\frac{1}{2}, \frac{1}{2}]^3$ | Position inside a cell in units of its edge |
| $\mu_{i,k}$; $\Sigma_{i,k}$ | Mean and covariance of splat i in phase k |
| $N_{i,k}$; $g_{i,k}$ | Normalized shape of splat i in phase k; its mean projected area relative to the isotropic Gaussian |
| $c_{i,k}$; $c^{\circ}{}_{i,k}$; $\alpha_{i,k}$ | Shadowed color; unshadowed color; opacity |
| $m_{i,k}$; $C_{i,k}$ | Centroid and central second moment of $\tau_k$ in cell i |
| $\alpha_0$; $\alpha_{min}$ | Opacity given to a retained faint splat; smallest fragment contribution that is drawn |
| t; a, b; f | Continuous time; neighboring phases; blend weight |
| n, d | Unit normal and offset of the cut plane |
| $u_k$(x) | Displacement from the reference phase to phase k |

Table S2: Parameters and the values used in the experiments.

| Symbol | Parameter | Value | Role |
| --- | --- | --- | --- |
| M | Target number of splats | 3 × $10^6$ (main); 1 × $10^6$, 2 × $10^6$ | Factor |
| κ | Splat scale relative to the cell edge | 0.55 | Fixed (from CTBakeGS) |
| $\alpha_0$ | Opacity of a retained faint splat (3.7) | 0.01 | Fixed (from CTBakeGS) |
| — | Partition (3.2) | From all phases; from one phase | Factor |
| q | Samples per axis for the moments (7) | 4 | Fixed |
| ε | Variance floor in (8) | 0.01 | Fixed |
| — | Quantization of shape | 8 bits per entry; diagonal over [0, 2], off-diagonal over [−2, 2] | Fixed |
| — | Sub-cell moments (3.3) | On; off | Factor |
| — | Opacity under a changed shape (3.3) | Corrected by (10); unchanged | Factor |
| — | Directions for (9); lower bound of g | 128, evenly spread over the sphere; 0.25 | Fixed |
| — | Shading normal in the bake (3.4) | Outward (11); turned toward a fixed direction | Factor |
| — | Cut color (3.6) | On; off | Factor |
| D | Falloff distance in (15) | 45 mm (released converter); 30 mm in the comparisons of Section 5; 6 to 150 mm in Table S7 | Factor (rendering time) |
| β | Near-edge factor in (15) | 1.5 | Fixed |
| — | Truncation at the cut plane | Exact (13); by splat center | Factor (rendering time) |
| $\alpha_{min}$ | Cutoff for a fragment (3.7) | 2 × $10^{-4}$; 1/255 | Factor (rendering time) |
| — | Render target (3.7) | 16-bit floating point | Fixed |
| — | Support over time | Eulerian; Lagrangian (16); re-partitioned per phase | Factor |

| Symbol | Parameter | Value | Role |
|---|---|---|---|
| $J_{min}$, $J_{max}$ | Clamp of the Jacobian determinant in (16) | 0.3, 3 | Fixed |
| — | Temporal reconstruction | Linear (12); hold | Factor (rendering time) |
| — | Resolution of the light volume | 112 cells along the longest axis | Fixed (from CTBakeGS) |
| — | Smoothing of the input volume | One pass of the kernel [1 2 1]/4 along each axis, applied before rendering and baking (the same volume for the reference and the splats) | Fixed (default of the converter) |

Table S3: Independent variables and their levels.

| Factor | Levels | Main level | Applied at |
|---|---|---|---|
| Support over time | Eulerian; Lagrangian; re-partitioned per phase | Eulerian | Conversion |
| Partition | From all phases; from one phase | All phases | Conversion |
| Sub-cell moments | On; off | On | Conversion |
| Opacity under a changed shape | Corrected by (10); unchanged | Corrected | Conversion |
| Shading normal | Outward (11); turned toward a fixed direction | Outward | Conversion |
| Cut color | On; off | On | Conversion |
| Target splat count M | $1 \times 10^6$; $2 \times 10^6$; $3 \times 10^6$ | $3 \times 10^6$ | Conversion |
| Falloff distance D | 6; 12; 20; 30; 45; 60; 80; 100; 150 mm | 30 mm | Rendering |
| Truncation at the plane | Exact; by splat center | Exact | Rendering |
| Fragment cutoff $\alpha_{min}$ | $2 \times 10^{-4}$; 1/255 | $2 \times 10^{-4}$ | Rendering |
| Temporal reconstruction | Linear; hold | Linear | Rendering |
| Data set and transfer function | 8 cases × 4 transfer functions | — | — |

## Registration settings

Where a data set includes no displacement field, the field from the reference phase to every other phase is computed with elastix [41], using a B-spline transform with 12 mm control-point spacing, normalized cross-correlation, four resolution levels, 300 iterations per level and 8000 random samples per iteration, on images reduced by a factor of two along every axis with a voxel size below 1.2 mm. Fields are stored on a 4 mm grid with a resolution of 0.01 mm. Their accuracy is assessed by the target registration error on the landmarks, the normalized cross-correlation with the reference phase, and the fraction of grid points with a non-positive Jacobian determinant. Registration is required only for the Lagrangian variant; the proposed conversion uses the volumes alone.

Table S4: Paired differences over the eight data sets (condition A minus condition B, foreground PSNR in dB; moving pixels for Section 5.3 and the interpolation row of Section 5.4), with the 95% confidence interval from the $t$ distribution, the number of data sets with a positive difference, the $p$ value of a paired $t$-test and the $p$ value after Holm's correction within each subsection of Section 5. With eight data sets, the smallest two-sided $p$ of an exact Wilcoxon signed-rank test is 0.0078; the $p$ values indicate how consistent a difference is over these data sets, not over a population.

| Comparison | Transfer function | Mean (dB) | 95% CI (dB) | Data sets > 0 | $p$ | $p$, Holm |
|---|---|---|---|---|---|---|
| Proposed minus separate per phase, wide (Sec. 5.1) | Air | 0.23 | [−0.77, 1.24] | 3/8 | 0.602 | 1.000 |
| | Lung with vessels | 1.71 | [1.29, 2.12] | 8/8 | < 0.001 | < 0.001 |
| | Skin and bone | 1.63 | [1.08, 2.19] | 8/8 | < 0.001 | 0.003 |
| | Bone | 0.75 | [0.36, 1.14] | 8/8 | 0.002 | 0.032 |
| Proposed minus separate per phase, 4× close-up (Sec. 5.1) | Air | 1.19 | [0.29, 2.10] | 7/8 | 0.017 | 0.170 |
| | Lung with vessels | 1.30 | [0.81, 1.79] | 8/8 | < 0.001 | 0.006 |
| | Skin and bone | 0.89 | [0.54, 1.24] | 8/8 | < 0.001 | 0.008 |
| | Bone | 0.55 | [0.21, 0.89] | 8/8 | 0.007 | 0.072 |
| Proposed minus separate per phase, cut (Sec. 5.1) | Air | 0.08 | [−0.95, 1.10] | 4/8 | 0.862 | 1.000 |
| | Lung with vessels | 7.34 | [6.53, 8.15] | 8/8 | < 0.001 | < 0.001 |
| | Skin and bone | 6.07 | [4.49, 7.65] | 8/8 | < 0.001 | < 0.001 |
| | Bone | 2.72 | [0.39, 5.05] | 8/8 | 0.028 | 0.254 |
| Plain (shared) minus separate per phase, wide (Sec. 5.1) | Air | −0.03 | [−0.25, 0.18] | 1/8 | 0.743 | 1.000 |

| Comparison | Transfer function | Mean (dB) | 95% CI (dB) | Data sets > 0 | $p$ | $p$, Holm |
|---|---|---|---|---|---|---|
| | Lung with vessels | −0.14 | [−0.27, −0.01] | 1/8 | 0.037 | 0.300 |
| | Skin and bone | −0.06 | [−0.17, 0.04] | 2/8 | 0.182 | 1.000 |
| | Bone | −0.99 | [−1.19, −0.78] | 0/8 | < 0.001 | < 0.001 |
| Plain (shared) minus separate per phase, cut (Sec. 5.1) | Air | −0.10 | [−0.34, 0.15] | 1/8 | 0.381 | 1.000 |
| | Lung with vessels | −0.00 | [−0.01, 0.00] | 3/8 | 0.201 | 1.000 |
| | Skin and bone | −0.00 | [−0.01, 0.00] | 3/8 | 0.414 | 1.000 |
| | Bone | −0.58 | [−0.92, −0.24] | 0/8 | 0.005 | 0.059 |
| Sub-cell moments, with minus without, wide (Sec. 5.2) | Air | 0.26 | [−0.55, 1.08] | 3/8 | 0.472 | 1.000 |
| | Lung with vessels | 1.85 | [1.43, 2.26] | 8/8 | < 0.001 | < 0.001 |
| | Skin and bone | 1.69 | [1.14, 2.25] | 8/8 | < 0.001 | 0.009 |
| | Bone | 1.74 | [1.36, 2.11] | 8/8 | < 0.001 | < 0.001 |
| Sub-cell moments, with minus without, 4× close-up (Sec. 5.2) | Air | 1.25 | [0.44, 2.06] | 7/8 | 0.008 | 0.334 |
| | Lung with vessels | 1.47 | [1.02, 1.92] | 8/8 | < 0.001 | 0.006 |
| | Skin and bone | 0.93 | [0.55, 1.31] | 8/8 | < 0.001 | 0.032 |
| | Bone | 1.65 | [1.36, 1.95] | 8/8 | < 0.001 | < 0.001 |
| Sub-cell moments, with minus without, 4× close-up, opposite side (Sec. 5.2) | Air | 1.16 | [0.28, 2.05] | 7/8 | 0.017 | 0.597 |
| | Lung with vessels | 0.96 | [0.26, 1.66] | 7/8 | 0.014 | 0.524 |
| | Skin and bone | 0.45 | [−0.17, 1.08] | 6/8 | 0.132 | 1.000 |
| | Bone | 1.67 | [1.31, 2.04] | 8/8 | < 0.001 | < 0.001 |
| Sub-cell moments, with minus without, cut (Sec. 5.2) | Air | 0.04 | [−0.74, 0.82] | 3/8 | 0.902 | 1.000 |
| | Lung with vessels | 0.10 | [−0.05, 0.24] | 7/8 | 0.153 | 1.000 |
| | Skin and bone | 0.20 | [0.11, 0.29] | 8/8 | 0.001 | 0.059 |
| | Bone | 1.30 | [1.06, 1.55] | 8/8 | < 0.001 | < 0.001 |
| Outward normal, with minus without, wide (Sec. 5.2) | Air | 1.06 | [0.90, 1.23] | 8/8 | < 0.001 | < 0.001 |
| | Lung with vessels | 0.87 | [0.64, 1.11] | 8/8 | < 0.001 | 0.003 |
| | Skin and bone | 1.61 | [1.23, 1.99] | 8/8 | < 0.001 | 0.001 |
| | Bone | 1.78 | [1.52, 2.05] | 8/8 | < 0.001 | < 0.001 |
| Outward normal, with minus without, 4× close-up (Sec. 5.2) | Air | 2.00 | [1.55, 2.45] | 8/8 | < 0.001 | < 0.001 |
| | Lung with vessels | −0.66 | [−1.19, −0.13] | 1/8 | 0.022 | 0.761 |
| | Skin and bone | −0.24 | [−0.73, 0.24] | 2/8 | 0.277 | 1.000 |
| | Bone | 0.58 | [0.26, 0.91] | 8/8 | 0.004 | 0.169 |
| Outward normal, with minus without, 4× close-up, opposite side (Sec. 5.2) | Air | 2.08 | [1.88, 2.28] | 8/8 | < 0.001 | < 0.001 |
| | Lung with vessels | 0.98 | [0.17, 1.79] | 6/8 | 0.025 | 0.816 |
| | Skin and bone | 2.94 | [1.98, 3.90] | 8/8 | < 0.001 | 0.008 |
| | Bone | 2.23 | [1.98, 2.48] | 8/8 | < 0.001 | < 0.001 |
| Outward normal, with minus without, cut (Sec. 5.2) | Air | 2.07 | [0.27, 3.87] | 6/8 | 0.030 | 0.952 |
| | Lung with vessels | −0.00 | [−0.28, 0.28] | 5/8 | 0.999 | 1.000 |
| | Skin and bone | 0.02 | [−0.32, 0.35] | 4/8 | 0.918 | 1.000 |
| | Bone | 1.03 | [0.71, 1.34] | 8/8 | < 0.001 | 0.006 |
| Cut color, with minus without, cut (Sec. 5.2) | Air | 0.27 | [−0.24, 0.78] | 5/8 | 0.253 | 1.000 |
| | Lung with vessels | 7.33 | [6.50, 8.16] | 8/8 | < 0.001 | < 0.001 |
| | Skin and bone | 6.04 | [4.46, 7.63] | 8/8 | < 0.001 | 0.002 |
| | Bone | 2.45 | [0.01, 4.88] | 8/8 | 0.049 | 1.000 |
| Opacity correction, with minus without, wide (Sec. 5.2) | Air | 0.36 | [0.00, 0.72] | 7/8 | 0.050 | 1.000 |
| | Lung with vessels | 0.52 | [0.38, 0.67] | 8/8 | < 0.001 | 0.003 |
| | Skin and bone | 0.87 | [0.28, 1.46] | 8/8 | 0.010 | 0.399 |
| | Bone | −0.08 | [−0.17, 0.00] | 2/8 | 0.058 | 1.000 |
| Opacity correction, with minus without, 4× close-up (Sec. 5.2) | Air | −0.35 | [−0.74, 0.04] | 2/8 | 0.070 | 1.000 |
| | Lung with vessels | 1.68 | [1.03, 2.34] | 8/8 | < 0.001 | 0.024 |
| | Skin and bone | 0.32 | [−0.01, 0.65] | 6/8 | 0.056 | 1.000 |
| | Bone | −0.26 | [−0.32, −0.20] | 0/8 | < 0.001 | < 0.001 |
| Opacity correction, with minus without, 4× close-up, opposite side (Sec. 5.2) | Air | −0.39 | [−1.25, 0.46] | 3/8 | 0.314 | 1.000 |
| | Lung with vessels | 0.29 | [−0.68, 1.25] | 6/8 | 0.504 | 1.000 |
| | Skin and bone | 0.47 | [0.18, 0.75] | 8/8 | 0.006 | 0.247 |
| | Bone | −0.19 | [−0.30, −0.09] | 1/8 | 0.003 | 0.137 |
| Opacity correction, with minus without, cut (Sec. 5.2) | Air | −0.16 | [−0.74, 0.41] | 3/8 | 0.523 | 1.000 |
| | Lung with vessels | −0.01 | [−0.10, 0.08] | 4/8 | 0.857 | 1.000 |
| | Skin and bone | −0.04 | [−0.19, 0.11] | 4/8 | 0.520 | 1.000 |
| | Bone | −0.04 | [−0.17, 0.09] | 4/8 | 0.522 | 1.000 |

| Comparison | Transfer function | Mean (dB) | 95% CI (dB) | Data sets > 0 | $p$ | $p$, Holm |
|---|---|---|---|---|---|---|
| Partition from all phases, with minus without, wide (Sec. 5.2) | Air | 1.48 | [−0.64, 3.60] | 8/8 | 0.144 | 1.000 |
| | Lung with vessels | −0.06 | [−0.26, 0.13] | 2/8 | 0.462 | 1.000 |
| | Skin and bone | −0.03 | [−0.10, 0.03] | 3/8 | 0.269 | 1.000 |
| | Bone | −0.46 | [−0.77, −0.15] | 2/8 | 0.010 | 0.399 |
| Partition from all phases, with minus without, 4× close-up (Sec. 5.2) | Air | 2.40 | [0.16, 4.65] | 8/8 | 0.039 | 1.000 |
| | Lung with vessels | −0.15 | [−0.20, −0.09] | 0/8 | < 0.001 | 0.015 |
| | Skin and bone | 0.03 | [−0.03, 0.10] | 6/8 | 0.267 | 1.000 |
| | Bone | −0.22 | [−0.92, 0.47] | 3/8 | 0.473 | 1.000 |
| Partition from all phases, with minus without, 4× close-up, opposite side (Sec. 5.2) | Air | 1.36 | [−0.69, 3.41] | 8/8 | 0.160 | 1.000 |
| | Lung with vessels | −0.69 | [−1.52, 0.13] | 3/8 | 0.086 | 1.000 |
| | Skin and bone | −0.15 | [−0.25, −0.06] | 0/8 | 0.006 | 0.247 |
| | Bone | −0.51 | [−1.11, 0.09] | 3/8 | 0.086 | 1.000 |
| Partition from all phases, with minus without, cut (Sec. 5.2) | Air | 1.58 | [−1.11, 4.28] | 6/8 | 0.207 | 1.000 |
| | Lung with vessels | 0.06 | [−0.05, 0.17] | 5/8 | 0.213 | 1.000 |
| | Skin and bone | 0.08 | [−0.01, 0.18] | 7/8 | 0.085 | 1.000 |
| | Bone | −0.44 | [−0.76, −0.12] | 2/8 | 0.014 | 0.524 |
| Interpolate minus hold, s = 1, moving pixels (Sec. 5.3) | Air | −0.18 | [−0.49, 0.12] | 2/8 | 0.201 | 0.232 |
| | Lung with vessels | −0.31 | [−0.73, 0.10] | 2/8 | 0.116 | 0.232 |
| | Skin and bone | 0.56 | [0.42, 0.70] | 8/8 | < 0.001 | < 0.001 |
| | Bone | 0.71 | [0.43, 0.99] | 8/8 | < 0.001 | 0.002 |
| Moved by registration minus proposed, wide (Sec. 5.4) | Air | −0.29 | [−1.12, 0.53] | 5/8 | 0.431 | 1.000 |
| | Lung with vessels | −0.33 | [−0.78, 0.13] | 3/8 | 0.131 | 0.789 |
| | Skin and bone | −0.27 | [−0.47, −0.08] | 0/8 | 0.013 | 0.121 |
| | Bone | 0.13 | [−0.25, 0.51] | 4/8 | 0.460 | 1.000 |
| Moved by registration minus proposed, 4× close-up, opposite side (Sec. 5.4) | Air | −0.19 | [−0.79, 0.41] | 4/8 | 0.481 | 1.000 |
| | Lung with vessels | 0.65 | [−0.14, 1.44] | 5/8 | 0.094 | 0.655 |
| | Skin and bone | 0.10 | [0.01, 0.20] | 7/8 | 0.029 | 0.236 |
| | Bone | 0.80 | [0.49, 1.11] | 8/8 | < 0.001 | 0.006 |
| Moved minus proposed, interpolation s = 1, moving pixels (Sec. 5.4) | Air | 1.48 | [0.81, 2.16] | 8/8 | 0.001 | 0.014 |
| | Lung with vessels | −0.05 | [−0.86, 0.75] | 6/8 | 0.885 | 1.000 |
| | Skin and bone | −0.21 | [−0.34, −0.08] | 1/8 | 0.006 | 0.063 |
| | Bone | −0.06 | [−0.73, 0.61] | 4/8 | 0.842 | 1.000 |
| Cutoff $2 \times 10^{-4}$ minus 1/255, wide (Sec. 5.6) | Air | 10.13 | [8.29, 11.97] | 8/8 | < 0.001 | < 0.001 |
| | Lung with vessels | 0.04 | [−0.01, 0.09] | 6/8 | 0.101 | 0.203 |
| | Skin and bone | 4.38 | [1.86, 6.89] | 8/8 | 0.005 | 0.014 |
| | Bone | 0.35 | [−0.38, 1.07] | 3/8 | 0.297 | 0.297 |

Table S5: Change in foreground PSNR (dB) when one part is removed or replaced (condition minus proposed), mean over eight data sets. Negative values mean that the part helps.

| Removed or replaced | Transfer function | Wide | Zoom 4× | Zoom 4×, opposite side | Cut |
|---|---|---|---|---|---|
| Sub-cell moments (3.3) | Air | −0.26 | −1.25 | −1.16 | −0.04 |
| | Lung with vessels | −1.85 | −1.47 | −0.96 | −0.10 |
| | Skin and bone | −1.69 | −0.93 | −0.45 | −0.20 |
| | Bone | −1.74 | −1.65 | −1.67 | −1.30 |
| Opacity correction (3.3) | Air | −0.36 | +0.35 | +0.39 | +0.16 |
| | Lung with vessels | −0.52 | −1.68 | −0.29 | +0.01 |
| | Skin and bone | −0.87 | −0.32 | −0.47 | +0.04 |
| | Bone | +0.08 | +0.26 | +0.19 | +0.04 |
| Normal turned toward a fixed view (3.4) | Air | −1.06 | −2.00 | −2.08 | −2.07 |
| | Lung with vessels | −0.87 | +0.66 | −0.98 | 0.00 |
| | Skin and bone | −1.61 | +0.24 | −2.94 | −0.02 |
| | Bone | −1.78 | −0.58 | −2.23 | −1.03 |
| Cut color (3.6) | Air | 0.00 | 0.00 | 0.00 | −0.27 |

| Removed or replaced | Transfer function | Wide | Zoom 4× | Zoom 4×, opposite side | Cut |
|---|---|---|---|---|---|
| | Lung with vessels | 0.00 | 0.00 | 0.00 | −7.33 |
| | Skin and bone | 0.00 | 0.00 | 0.00 | −6.04 |
| | Bone | 0.00 | 0.00 | 0.00 | −2.45 |
| Partition from the reference phase only (3.2) | Air | −1.48 | −2.40 | −1.36 | −1.58 |
| | Lung with vessels | +0.06 | +0.15 | +0.69 | −0.06 |
| | Skin and bone | +0.03 | −0.03 | +0.15 | −0.08 |
| | Bone | +0.46 | +0.22 | +0.51 | +0.44 |

Table S6: Leave one phase out: PSNR (dB) on the pixels that move, wide views, when phase k is shown by holding phase $k - s$ or by interpolating halfway between $k - s$ and $k + s$, mean over eight data sets.

| Transfer function | Condition | s = 1, hold | s = 1, interpolate | s = 3, hold | s = 3, interpolate |
|---|---|---|---|---|---|
| Air | Proposed | 24.55 | 24.37 | 22.60 | 22.05 |
| | Moved by registration | 24.43 | 25.85 | 22.59 | 23.02 |
| Lung with vessels | Proposed | 23.87 | 23.56 | 22.97 | 22.25 |
| | Moved by registration | 23.18 | 23.50 | 22.56 | 22.89 |
| Skin and bone | Proposed | 24.93 | 25.49 | 24.18 | 24.65 |
| | Moved by registration | 24.73 | 25.28 | 24.01 | 24.47 |
| Bone | Proposed | 21.24 | 21.95 | 20.02 | 20.53 |
| | Moved by registration | 21.28 | 21.89 | 19.98 | 20.24 |

## Truncation at the cut plane

Exact truncation (13) and clipping by the splat center differ only along the cut edge, so they were compared, at two phases and with $D = 30$ mm, on the pixels where the two renderings differ by more than 12/255 in any channel, by the PSNR against the reference over these pixels and by their share of the image. Over whole cut views, the two gave the same PSNR (within 0.04 dB). The affected pixels were 0.1–0.5% of the image, and on them exact truncation was closer to the reference by 1.5, 1.0 and 2.7 dB for the lung with vessels, skin and bone, and bone, respectively.

Table S7: Loss in foreground PSNR (dB) of the cut and zoomed cut views at each falloff distance D, against the best distance of each run, mean over eight data sets.

| Transfer function | 6 mm | 12 mm | 20 mm | 30 mm | 45 mm | 60 mm | 80 mm | 100 mm | 150 mm |
|---|---|---|---|---|---|---|---|---|---|
| Air | 0.51 | 0.46 | 0.40 | 0.32 | 0.21 | 0.12 | 0.08 | 0.12 | 0.38 |
| Lung with vessels | 4.75 | 3.49 | 2.20 | 1.07 | 0.24 | 0.15 | 0.62 | 1.29 | 2.80 |
| Skin and bone | 4.16 | 3.23 | 2.21 | 1.22 | 0.34 | 0.12 | 0.44 | 1.04 | 2.56 |
| Bone | 0.47 | 0.23 | 0.09 | 0.09 | 0.31 | 0.66 | 1.18 | 1.68 | 2.70 |
| All 32 runs | 2.47 | 1.85 | 1.23 | 0.67 | 0.27 | 0.26 | 0.58 | 1.03 | 2.11 |

Table S8: Composition of the error (splats minus reference) in cut and wide views, cut color with $D = 45$ mm, mean over eight data sets (two phases; six cut views and two wide views per phase). Global: mean color offset; smooth: remaining error smoother than a Gaussian of 8 px standard deviation; fine: the rest, as shares of the mean squared error (the rest of 100% is the cross term). Fine detail: high-pass energy of the splat image relative to that of the reference.

| Transfer function | View class | Global (%) | Smooth (%) | Fine (%) | Fine detail, splats / reference |
|---|---|---|---|---|---|
| Air | Cut | 9 | 18 | 67 | 0.77 |
| Air | Cut, zoomed | 20 | 11 | 63 | 0.73 |
| Air | Wide | 4 | 23 | 67 | 0.73 |
| Lung with vessels | Cut | 9 | 45 | 29 | 0.77 |
| Lung with vessels | Cut, zoomed | 10 | 62 | 16 | 0.58 |
| Lung with vessels | Wide | 3 | 25 | 59 | 0.72 |
| Skin and bone | Cut | 7 | 49 | 33 | 0.65 |

| Transfer function | View class | Global (%) | Smooth (%) | Fine (%) | Fine detail, splats / reference |
|---|---|---|---|---|---|
| Skin and bone | Cut, zoomed | 10 | 62 | 17 | 0.50 |
| Skin and bone | Wide | 3 | 19 | 68 | 0.78 |
| Bone | Cut | 5 | 23 | 61 | 0.80 |
| Bone | Cut, zoomed | 6 | 40 | 41 | 0.69 |
| Bone | Wide | 3 | 8 | 81 | 0.83 |

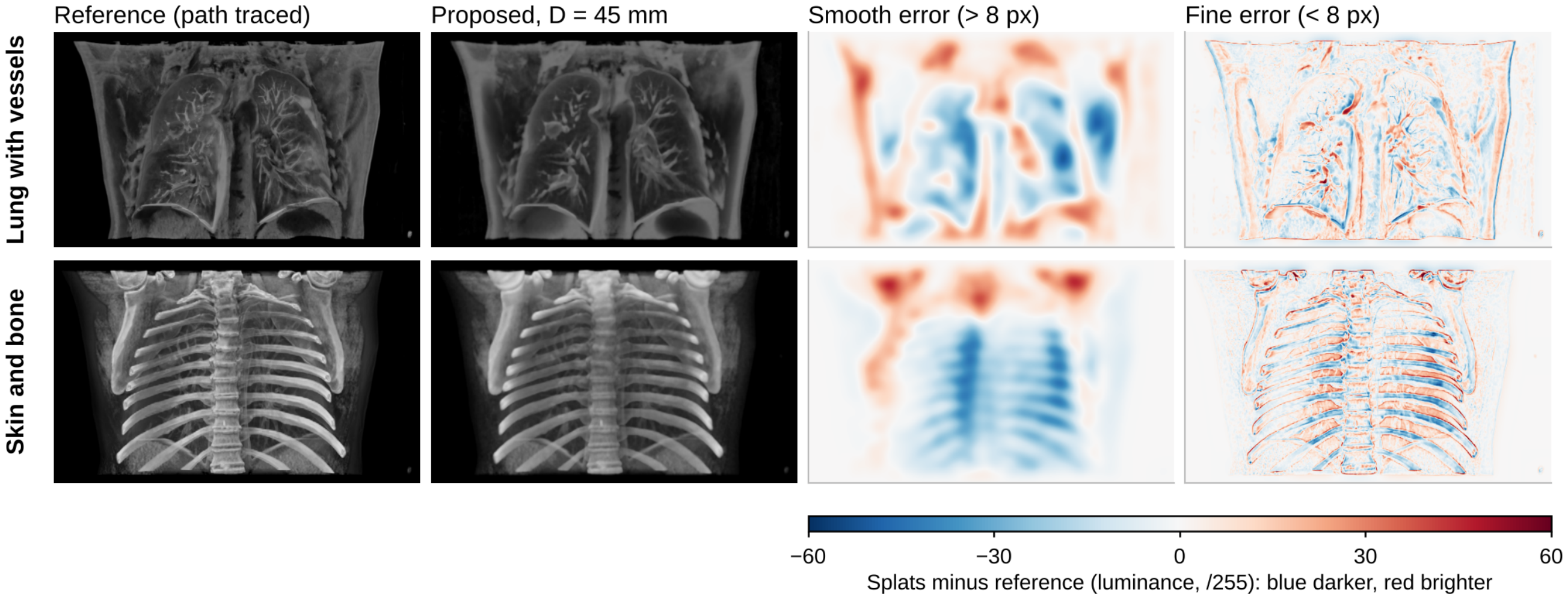



Figure S1: Where the error of cut views lies: DIR-Validation case 1, phase 0, cut view 1, proposed conversion with D = 45 mm. From left: reference, splats, the error smoother than 8 px and the finer error (luminance). Material near the cut face is too bright and material farther behind it, seen through the translucent tissue, too dark: the shadow baked before the cut.

Table S9: Splats kept, cell edge and foreground PSNR of the zoomed cut views for four conditions at the $3 \times 10^6$ target, mean over eight data sets. Splats of separate conversion: the largest phase. Cell edge: median over the cells of a set; not recorded for separate conversion.

| Transfer function | Condition | Splats ($10^6$) | Cell edge (voxels) | Zoomed cut (dB) |
|---|---|---|---|---|
| Air | Proposed | 1.56 | 1.54 | 34.25 |
| | Separate per phase | 1.17 | — | 33.90 |
| | Partition from the reference phase only | 1.74 | 1.42 | 32.46 |
| | Moved by registration | 1.61 | 1.42 | 33.56 |
| Lung with vessels | Proposed | 2.33 | 2.16 | 20.18 |
| | Separate per phase | 2.34 | — | 12.52 |
| | Partition from the reference phase only | 2.60 | 2.07 | 20.07 |
| | Moved by registration | 2.55 | 2.07 | 20.03 |
| Skin and bone | Proposed | 2.92 | 2.05 | 20.12 |
| | Separate per phase | 2.63 | — | 14.20 |
| | Partition from the reference phase only | 2.99 | 2.02 | 19.99 |
| | Moved by registration | 2.94 | 2.02 | 19.98 |
| Bone | Proposed | 0.82 | 1.46 | 24.95 |
| | Separate per phase | 1.09 | — | 22.46 |
| | Partition from the reference phase only | 1.29 | 1.23 | 25.37 |
| | Moved by registration | 1.27 | 1.23 | 24.73 |

}{}

\end{document}